\documentclass[11pt]{article}

\usepackage[T1]{fontenc}
\usepackage{lmodern}
\usepackage[margin=1in]{geometry}
\usepackage{amsmath,amssymb,amsthm}
\usepackage{longtable,booktabs,array}
\usepackage[table]{xcolor}
\usepackage[hidelinks]{hyperref}

\usepackage{authblk}

\usepackage{cleveref}

\newcommand{\etal}{et al.}
\newcommand{\AGL}{\operatorname{AGL}}
\newcommand{\FF}{\mathbb{F}}
\newcommand{\hd}{d_{\mathrm H}}

\newtheorem{theorem}{Theorem} 
\newtheorem{corollary}[theorem]{Corollary}
\newtheorem{lemma}[theorem]{Lemma}
\theoremstyle{definition}
\newtheorem{definition}[theorem]{Definition}

\title{Efficient Decoding of Permutation Arrays in the Hamming Metric}

\author[1]{Sergey Bereg} 
\author[1]{Md Sanaullah Miah} 
\author[1]{Md Saiful Islam} 

\affil[1]{Department of Computer Science, University of Texas at Dallas, 
Richardson, TX 75083 USA}

\date{}

\begin{document}
\maketitle

\begin{abstract}
We study the decoding of permutation arrays of length $n$ and minimum
Hamming distance at least $n-1$. Our main result is a deterministic
$O(n)$-time decoding algorithm for any such array that corrects up to
$\lfloor n/2\rfloor-1$ substitution errors using precomputed lookup
tables and a code representation of total size $O(n^3)$ words.
The algorithm is based on pair reconstruction and frequent-candidate
filtering. For arrays obtained by the partition and extension (PE)
from $s+1$ permutation blocks on $n-1$ symbols, we obtain a decoder
with running time $O((s+1)n)$ and a representation of size
$O((s+1)n^2)$ words. For the affine general linear group $\AGL(1,q)$
and PE arrays obtained from its slope blocks, we achieve $O(q)$-time
decoding without precomputed decoding tables, using code representations
of $O(1)$ and $O(q)$ words, respectively, beyond the fixed finite-field
representation. All decoders attain the guaranteed unique-decoding
radius and use $O(1)$ auxiliary words under a unit-cost model.
In addition, we establish improved lower bounds for $M(n,n-1)$, the
maximum cardinality of a permutation array of length $n$ and minimum
Hamming distance at least $n-1$, using the partition-and-extension method with arrays obtained from
affine groups and mutually orthogonal Latin squares. We present an
updated table of lower bounds for $3\leq n\leq600$.
\end{abstract}


\section{Introduction}
\label{sec:intro}

Permutation arrays (PAs), also referred to as permutation codes, have
been studied extensively in coding theory and combinatorial design theory.
One motivation for studying permutation arrays is their application to
power-line communications \cite{ColbournKloveLing2004,ChuColbournDukes2004}.
Much of the research on permutation arrays in the Hamming metric has
focused on constructing large sets of permutations with a prescribed
minimum distance. These constructions involve diverse techniques from
finite fields, permutation groups, combinatorial designs, and
computational combinatorics
\cite{ChuColbournDukes2004,BeregLevySudborough2018,BeregEtAl2020PE,BeregEtAl2025PP}.

Let $[n]=\{0,1,\ldots,n-1\}$, and let $S_n$ denote the symmetric group on
$[n]$. The Hamming distance between two permutations $\pi,\sigma\in S_n$
is defined as $\hd(\pi,\sigma)=\bigl|\{i\in[n]:\pi(i)\neq\sigma(i)\}\bigr|$.
For a permutation array $\mathcal{C}\subseteq S_n$ with at least two permutations, its minimum Hamming distance, $\operatorname{hd}(\mathcal{C})$, is defined as the smallest Hamming distance between any two distinct permutations in $\mathcal{C}$.
An $(n,d)$-PA is a permutation array on $n$ symbols with minimum Hamming
distance at least $d$. Let $M(n,d)$ denote the maximum cardinality of an
$(n,d)$-PA. Determining $M(n,d)$ is a challenging extremal problem, and
for many parameters only upper and lower bounds are known.

In this paper, we focus on the case $d=n-1$. Two distinct permutations
in an $(n,n-1)$-PA agree in at most one position. Let $N(n)$ denote the
maximum number of mutually orthogonal Latin squares (MOLS) of order $n$.
The relationship between MOLS and permutation arrays yields the bound
\cite{ColbournKloveLing2004}
\begin{equation}
    M(n,n-1)\geq nN(n).
    \label{eq:mols}
\end{equation}
On the other hand, fixing two distinct positions and considering the
ordered pairs of symbols in those positions gives the upper bound
\begin{equation}
    M(n,n-1)\leq n(n-1).
    \label{eq:upper}
\end{equation}
If $q$ is a prime power, the affine general linear group
$\AGL(1,q)=\{x\mapsto ax+b:\ a\in\FF_q^*,\ b\in\FF_q\}$,
viewed as a set of permutations of the finite field $\FF_q$, attains
this upper bound. Indeed, two distinct affine permutations agree in at
most one position, and $|\AGL(1,q)|=q(q-1)$. Thus,
$M(q,q-1)=q(q-1)$.
For other values of $n$, determining $M(n,n-1)$ is generally more
difficult. Improved lower bounds for $M(n,n-1)$ are also of interest
because they can be used as ingredients in recursive constructions of
permutation arrays \cite{BeregDukes2020}.

An effective approach to constructing large permutation arrays is the
\emph{partition-and-extension} (PE) method introduced by
Bereg et al.~\cite{BeregMoralesSudborough2017}. The main idea is to
select permutations from suitable blocks of an existing permutation array
and extend them by introducing a new symbol and a new position. Under
appropriate conditions, an $(n,d-1)$-PA can be used in this way to
construct an $(n+1,d)$-PA. The method is especially useful when the
underlying permutation array is obtained from MOLS or an affine
permutation group. In particular, for primes $p$, Bereg
et al.~\cite{BeregMoralesSudborough2017} established the asymptotic lower
bound
\begin{equation}
    M(p+1,p)\geq \frac{1}{2}p^{3/2}-O(p).
    \label{eq:previous-pe}
\end{equation}
This illustrates the potential of PE method to produce large arrays in cases
where direct constructions from MOLS give smaller guarantees.
We review the partition-and-extension method and its
specialization to affine permutation groups in
Sections~\ref{sec:pe} and~\ref{sec:affine-pe}, respectively.

While constructing large permutation arrays is an important combinatorial
problem, using these arrays as error-correcting codes also requires
methods for representing, encoding, and decoding their codewords.
An $(n,d)$-PA can uniquely correct up to
\begin{equation}
    t=\left\lfloor\frac{d-1}{2}\right\rfloor
    \label{eq:radius}
\end{equation}
substitution errors~\cite{Bailey2009}. Here a substitution replaces a symbol at a position
by another symbol of the alphabet, and a received word need not be a
permutation. The existence of a large permutation array, however, does not
in itself provide an efficient decoder. A direct decoding algorithm
compares the received word with all codewords in $\mathcal C$, requiring
$O(n|\mathcal C|)$ time in the worst case. Moreover, storing every
codeword explicitly requires $\Theta(n|\mathcal C|)$ symbols. Both costs
can be avoided when an appropriate compact description of the code and
an efficient decoding procedure are available.

The algebraic structure of permutation groups provides a basis for
constructing efficient decoding algorithms. Bailey
\cite{Bailey2006,Bailey2009} investigated the use of uncoverings-by-bases
for decoding permutation group codes. We review this framework and its
application to $\AGL(1,q)$ in Section~\ref{sec:group-decoding}.
In particular, Theorems~13 and~14 of~\cite{Bailey2009} yield
$O(q^2)$ decoding time and $O(q^3)$ lookup-table storage for
$\AGL(1,q)$ (see Corollary~\ref{cor:bailey-agl}).
For any $(n,n-1)$-PA, the values at two distinct positions
identify at most one codeword. In the affine case these values
also determine its parameters by a constant number of field
operations. However, an array obtained by the partition-and-extension method need not be a
permutation group, and the extension alters the original coordinate
values. This motivates a decoding framework that exploits both the
pair-reconstruction property of large-distance permutation arrays and
the structure of their representations, including after extension.

The main focus of this paper is the development of efficient decoding
algorithms for permutation arrays with large Hamming distance. Our main
result establishes that an arbitrary $(n,n-1)$-PA admits a deterministic
linear-time decoder, without requiring any algebraic structure of the code.

The following theorems assume the unit-cost model for word operations,
array access, and finite-field arithmetic. Each decoder attains the
guaranteed error-correction radius in Equation~\eqref{eq:radius} for the stated
minimum-distance bound and uses $O(1)$ auxiliary words, excluding the
stored representation, input, and output. Preprocessing is not included
in the decoding time. For PE arrays, we use the fixed extension rule
described in Section~\ref{sec:pe}.

\begin{theorem}\label{thm:arbitrary-decoding}
An arbitrary $(n,n-1)$-PA, $n\geq2$, can be decoded deterministically
in $O(n)$ time using precomputed lookup tables and a code
representation of total size $O(n^3)$ words.
\end{theorem}

For permutation arrays obtained by the partition-and-extension method, the structure of the underlying
blocks allows us to trade decoding time for reduced storage requirements.

\begin{theorem}\label{thm:general-pe-decoding}
An $(n+1,n)$-PA obtained by the partition-and-extension method 
from a distance-$n$
partition system with $s+1$ permutation blocks, $n\geq2$,
can be decoded deterministically in $O((s+1)n)$ time using a
representation of size $O((s+1)n^2)$ words, including precomputed
lookup tables for the underlying blocks.
\end{theorem}

By exploiting the algebraic structure of affine permutation groups,
we can achieve linear decoding time with substantially smaller
representations and without precomputed decoding tables.

\begin{theorem}\label{thm:affine-decoding}
For any prime power $q\geq3$, the permutation code $\AGL(1,q)$
and any $(q+1,q)$-PA obtained by the partition-and-extension method 
from its slope blocks
can be decoded deterministically in $O(q)$ time. Their respective
code representations require $O(1)$ and $O(q)$ words beyond the
fixed finite-field representation, without precomputed decoding
tables.
\end{theorem}

In addition to the decoding results, we investigate computational
methods for constructing large permutation arrays using the partition-and-extension method.  
We establish new lower bounds for $M(n,n-1)$ and present
an updated table of lower bounds for $3\leq n\leq600$.

The remainder of the paper is organized as follows. Section~2 introduces
the necessary definitions and reviews the partition-and-extension
method. Section~3 develops the pair-reconstruction framework and its
application to arbitrary and affine permutation arrays. Section~4
extends the framework to general and affine-based PE arrays. Section~5 presents computational
methods for finding improved partitions. Section~6 reports new lower
bounds for $M(n,n-1)$ and the corresponding computational results.
Finally, Section~7 concludes the paper and discusses directions for
future research.

\section{Preliminaries and Previous Results}
\label{sec:preliminaries}

\subsection{Decoding Permutation Group Codes}
\label{sec:group-decoding}

Bailey~\cite{Bailey2006,Bailey2009} developed a decoding framework
for permutation group codes based on uncoverings-by-bases.
Let $G\leq S_n$ be a nontrivial permutation group with minimum
Hamming distance $d=\hd(G)$, and let $t=\lfloor(d-1)/2\rfloor$
be its error-correction capability as in Equation~\eqref{eq:radius}.

\begin{definition}[Base]
A subset $B\subseteq[n]$ is a \emph{base} for $G$ if its
pointwise stabilizer in $G$ is trivial, that is,
$\{g\in G:g(i)=i\text{ for all }i\in B\} =\{\operatorname{id}\}$.
\end{definition}

Equivalently, every element of $G$ is uniquely determined by its
values on a base. For reconstruction using stabilizer chains, the
points of a base may be given a fixed ordering.

\begin{definition}[Uncovering-by-bases]
A family $\mathcal U$ of bases for $G$ is an
\emph{uncovering-by-bases} (UBB) if, for every subset
$E\subseteq[n]$ with $|E|\leq t$, there exists
$B\in\mathcal U$ such that $B\cap E=\emptyset$.
\end{definition}

Thus, if at most $t$ substitution errors occur, at least one base
in $\mathcal U$ consists entirely of error-free positions.
Bailey~\cite[Proposition~7]{Bailey2009} proved that an
uncovering-by-bases exists for every finite permutation group.
The following theorem summarizes the complexity of his decoding
algorithm.

\begin{theorem}[{Bailey~\cite[Theorems~13 and~14]{Bailey2009}}]
\label{thm:bailey-decoding}
Let $G\leq S_n$ be a nontrivial permutation group with minimum
Hamming distance $d$, let $\mathcal U$ be an uncovering-by-bases
for $G$, and let $b=\max_{B\in\mathcal U}|B|$.
Given precomputed lookup tables associated with the bases in
$\mathcal U$, Bailey's decoding algorithm corrects up to
$\lfloor(d-1)/2\rfloor$ substitution errors in
$O(|\mathcal U|bn)$ time. The algorithm uses $O(n)$ working
space and $O(|\mathcal U|bn^2)$ storage for the lookup tables.
\end{theorem}

The algorithm considers each base in $\mathcal U$, attempts to
reconstruct an element of $G$ agreeing with the received word on
that base, and tests whether the reconstructed permutation lies
within Hamming distance $t$ of the received word. The UBB property
ensures that the transmitted permutation is reconstructed for at
least one base if at most $t$ errors occur. By Equation~\eqref{eq:radius},
no other codeword can lie within that distance. The stated time
bound does not include the computation of the UBB or the lookup
tables. The theorem also applies when the received word is not a
permutation.

We next specialize this framework to affine permutation groups.
Let $q\geq3$ be a prime power. Since $\AGL(1,q)$ is sharply
$2$-transitive on $\FF_q$, every pair of distinct field elements
forms a base. Its minimum Hamming distance is $q-1$, and its
error-correction capability is
$t=\left\lfloor q/2\right\rfloor -1$.
Following Bailey~\cite[Construction~4.3]{Bailey2006}, choose
$t+1=\lfloor q/2\rfloor$ pairwise disjoint pairs of positions.
These pairs form a UBB, since a set of at most $t$ positions
cannot meet all $t+1$ pairs. Moreover, this UBB has minimum
cardinality: if a family contains at most $t$ bases, choosing
one point from each base yields a set of at most $t$ positions
intersecting every base in the family.

\begin{corollary}[{of Bailey's results~\cite{Bailey2006,Bailey2009}}]
\label{cor:bailey-agl}
For any prime power $q\geq3$, Bailey's decoding framework in
Theorem~\ref{thm:bailey-decoding} gives a decoder for $\AGL(1,q)$
that corrects up to $\lfloor q/2\rfloor-1$ substitution errors
in $O(q^2)$ time, using $O(q^3)$ lookup-table storage and $O(q)$
working space.
\end{corollary}

\begin{proof}
Apply Theorem~\ref{thm:bailey-decoding} with $n=q$, $b=2$, and
$|\mathcal U|=\lfloor q/2\rfloor$. The time bound is
$O(|\mathcal U|bq)=O(q^2)$, and the lookup-table storage bound
is $O(|\mathcal U|bq^2)=O(q^3)$.
\end{proof}

The cubic storage bound in Corollary~\ref{cor:bailey-agl} refers
specifically to the general lookup-table implementation of
Theorems~13 and~14 in~\cite{Bailey2009}, rather than an inherent
storage requirement of affine decoding. Indeed, all ordered
pairs of distinct positions are in a single orbit under
$\AGL(1,q)$, so the single-orbit refinement in
\cite[Theorem~35]{Bailey2009} reduces this lookup-table bound
further to $O(q^2)$. Moreover, in the affine case each candidate
can be reconstructed directly from two coordinate values and
checked in $O(q)$ time, without storing group-theoretic tables
at all. Testing the $\lfloor q/2\rfloor$ disjoint pairs by this
method still gives a quadratic-time decoder. We use this
quadratic-time implementation as a benchmark for the linear-time
affine decoder in Theorem~\ref{thm:affine-decoding}. Permutation arrays obtained
by partition and extension, however, do not generally form
permutation groups, so the group decoding framework does not
apply directly to them.

\subsection{Permutation Arrays from Mutually Orthogonal Latin Squares}
\label{sec:mols}

Colbourn \etal~\cite{ColbournKloveLing2004} established
inequality~\eqref{eq:mols}, relating the maximum cardinality of an
$(n,n-1)$-PA to the maximum number of MOLS of order $n$.
We describe their construction below, since the resulting decomposition
into permutation blocks is used in the PE method.

A Latin square of order $n$ is an $n\times n$ array with entries
in $[n]$ such that each symbol occurs exactly once in each row
and in each column. Two Latin squares $L$ and $L'$ are
\emph{orthogonal} if the $n^2$ ordered pairs
$(L(r,c),L'(r,c))$, for $(r,c)\in[n]\times[n]$, are distinct.
A collection of Latin squares is mutually orthogonal if every
pair of distinct squares in the collection is orthogonal.

Suppose that $L_1,\ldots,L_k$ are MOLS of order $n$. For each
$i\in\{1,\ldots,k\}$ and each symbol $u\in[n]$, define a
permutation $\pi_{i,u}$ on $[n]$ by
$L_i(r,\pi_{i,u}(r))=u, r\in[n]$.
The Latin square property ensures that $\pi_{i,u}$ is a
permutation. For a fixed $i$, define the block
$M_i=\{\pi_{i,u}:u\in[n]\}$.
Two permutations in the same block corresponding to distinct
symbols differ at every position. Two permutations from distinct
blocks agree at exactly one position: for any two symbols $u,v$,
orthogonality ensures that there is exactly one cell $(r,c)$
with $L_i(r,c)=u$ and $L_j(r,c)=v$. Consequently,
\begin{equation}
    |M_i|=n,\qquad \hd(M_i)=n,\qquad
    \hd(M_i,M_j)=n-1\quad (i\ne j),
    \label{eq:mols-block-distances}
\end{equation}
where, for two nonempty arrays $A,B\subseteq S_n$, we write
$\hd(A,B)=\min_{\pi\in A,\,\sigma\in B}\hd(\pi,\sigma)$.
For $n\geq2$, the union of these $k$ blocks is therefore an
$(n,n-1)$-PA of size $kn$, establishing~\eqref{eq:mols}.

The decomposition into blocks of internal distance $n$ and
mutual distance $n-1$ is precisely the structure needed by the
PE method described next.

\subsection{The Partition-and-Extension Method}
\label{sec:pe}

The partition-and-extension method was introduced by
Bereg \etal~\cite{BeregMoralesSudborough2017} and subsequently
generalized in~\cite{BeregEtAl2020PE}. 
Let $M_1,\ldots,M_{s+1}\subseteq S_n$ be pairwise disjoint
permutation arrays. The last block will be used differently
from the first $s$ blocks. Let
$\mathcal P=(P_1,\ldots,P_s)$ and
$\mathcal Q=(Q_1,\ldots,Q_s)$ be ordered partitions of $[n]$,
representing positions and symbols, respectively.

\begin{definition}[Distance-$d$ partition system]
\label{def:partition-system}
For $2\leq d\leq n$ and $s\geq1$, a triple
$\Pi=(\mathcal M,\mathcal P,\mathcal Q)$, where
$\mathcal M=(M_1,\ldots,M_{s+1})$ and $\mathcal P,\mathcal Q$
are as above, is a \emph{distance-$d$ partition system} if
\begin{align}
    \hd(\pi,\sigma)&\geq d
    &&\text{for distinct $\pi,\sigma\in M_i$, $1\leq i\leq s+1$,}
    \label{eq:pe-internal}\\
    \hd(\pi,\sigma)&\geq d-1
    &&\text{for $\pi\in M_i$, $\sigma\in M_j$, $1\leq i<j\leq s+1$.}
    \label{eq:pe-external}
\end{align}
\end{definition}

For $1\leq i\leq s$, a permutation $\pi\in M_i$ is
\emph{covered} if there is a position $x\in P_i$ with
$\pi(x)\in Q_i$. Write
\begin{equation}
    \operatorname{cov}_{\Pi}(M_i)=
    \{\pi\in M_i:\pi(P_i)\cap Q_i\ne\emptyset\}.
    \label{eq:covered}
\end{equation}
For every covered permutation $\pi$, select one such position
$k(\pi)\in P_i$. To make the construction deterministic, we
fix the selection rule in advance, for example by choosing
the smallest eligible position in a fixed ordering.

Let $\infty$ be a new symbol and also the label of a new
position. For any $k\in[n]$, the \emph{extension} of
$\pi\in S_n$ at position $k$ is the permutation on
$[n]\cup\{\infty\}$ given by
\begin{equation}
    \operatorname{ext}_k(\pi)(x)=
    \begin{cases}
        \infty, & x=k,\\
        \pi(k), & x=\infty,\\
        \pi(x), & x\in[n]\setminus\{k\}.
    \end{cases}
    \label{eq:extension}
\end{equation}
We also define $\operatorname{ext}_{\infty}(\pi)$ by leaving
$\pi$ unchanged at its original positions and assigning
$\infty$ to the new position. For a fixed selection rule, let
\begin{align*}
    \operatorname{ext}(M_i)&=
    \{\operatorname{ext}_{k(\pi)}(\pi):
       \pi\in\operatorname{cov}_{\Pi}(M_i)\},
       &&1\leq i\leq s,\\
    \operatorname{ext}(M_{s+1})&=
    \{\operatorname{ext}_{\infty}(\pi):\pi\in M_{s+1}\}.
\end{align*}
The resulting permutation array, called a \emph{PE array}, is
\begin{equation}
    \operatorname{ext}(\Pi)=
    \bigcup_{i=1}^{s+1}\operatorname{ext}(M_i).
    \label{eq:pe-array}
\end{equation}

The extension is injective on the selected permutations.
Indeed, the original permutation is recovered by removing the
new coordinate and, if $\infty$ occurs at an original position,
replacing it there by the symbol stored at the new coordinate.
It follows that
\begin{equation}
    |\operatorname{ext}(\Pi)|=
    |M_{s+1}|+\sum_{i=1}^{s}|\operatorname{cov}_{\Pi}(M_i)|.
    \label{eq:pe-cardinality}
\end{equation}
In particular, the cardinality is independent of the rule for
selecting an eligible position in each covered permutation.
The following result guarantees the distance of the PE array.

\begin{theorem}[{Bereg et al.~\cite{BeregMoralesSudborough2017,BeregEtAl2020PE}}]
\label{thm:pe}
If $\Pi$ is a distance-$d$ partition system on $[n]$, then
$\operatorname{ext}(\Pi)$ is an $(n+1,d)$-PA.
\end{theorem}

\begin{proof}
For two distinct permutations in the same block, extending them
can create at most one additional agreement: either at the common
extension position (if the positions are the same), with any
original agreement there transferred to the new coordinate, or
at the new coordinate (if the positions are different). For the
last block the new coordinate simply creates one agreement.
Thus the Hamming distance cannot decrease, since the length
increases by one. By~\eqref{eq:pe-internal}, the extended
permutations have distance at least $d$.

For permutations in two different blocks among the first $s$,
the extension positions belong to disjoint position sets and the
symbols moved to the new coordinate belong to disjoint symbol
sets. No additional agreement is created. If one of the two
permutations belongs to the last block, then its new coordinate
contains $\infty$, unlike that of the other permutation, and
again no additional agreement is created. Consequently, in either
case the distance increases by at least one and is at least $d$
by~\eqref{eq:pe-external}.
\end{proof}

In this paper we use the partition-and-extension method, 
which adds one position and one symbol. 
Sequential and parallel extensions, which introduce
more than one new symbol, are described in~\cite{BeregEtAl2020PE}.

\subsection{Partition and Extension of Affine Permutation Arrays}
\label{sec:affine-pe}

Let $q\geq3$ be a prime power. The affine group has a natural
block decomposition by slopes:
\begin{equation}
    \AGL(1,q)=\bigcup_{a\in\FF_q^*} M_a,
    \qquad M_a=\{f_{a,b}:b\in\FF_q\},
    \qquad f_{a,b}(x)=ax+b.
    \label{eq:slope-blocks}
\end{equation}
The block $M_1$ is the translation subgroup, and the other slope
blocks are its cosets. For distinct intercepts $b,b'$, the maps
$f_{a,b}$ and $f_{a,b'}$ disagree at every position. For distinct
slopes $a,a'$, the equation $ax+b=a'x+b'$ has exactly one solution
in $\FF_q$. Hence
\begin{equation}
    |M_a|=q,\qquad \hd(M_a)=q,\qquad
    \hd(M_a,M_{a'})=q-1\quad(a\ne a').
    \label{eq:affine-block-distances}
\end{equation}
These properties are analogous to~\eqref{eq:mols-block-distances}.

Select distinct slopes $a_1,\ldots,a_{s+1}\in\FF_q^*$, where
$1\leq s\leq q-2$, and let
$\mathcal P=(P_1,\ldots,P_s)$ and
$\mathcal Q=(Q_1,\ldots,Q_s)$ be partitions of $\FF_q$.
By~\eqref{eq:affine-block-distances},
$\Pi=((M_{a_1},\ldots,M_{a_{s+1}}),\mathcal P,\mathcal Q)$
is a distance-$q$ partition system (with $\FF_q$ in place of
$[q]$). Theorem~\ref{thm:pe} implies that
$\mathcal C=\operatorname{ext}(\Pi)$ is a $(q+1,q)$-PA.
The underlying affine permutations are represented by their
parameter pairs $(a,b)$. An affine permutation in block
$M_{a_i}$, with $i\leq s$, is covered if and only if
$ax+b\in Q_i$ for some $x\in P_i$, with $a=a_i$. Equivalently,
\begin{equation}
    b\in D_i:=Q_i-a_iP_i
        =\{y-a_i x:x\in P_i,\ y\in Q_i\}.
    \label{eq:affine-difference-set}
\end{equation}
Thus the covered permutations in $M_{a_i}$ are exactly the maps
$f_{a_i,b}$ with $b\in D_i$. Together with the $q$ permutations
from the last block, this yields
\begin{equation}
    |\mathcal C|=q+\sum_{i=1}^{s}|D_i|
        =q+\sum_{i=1}^{s}|Q_i-a_iP_i|.
    \label{eq:affine-pe-cardinality}
\end{equation}
This finite-field formulation allows us to count codewords without
generating the permutations of $\AGL(1,q)$ explicitly. We use
it in Section~5 to evaluate and improve partition systems.

\medskip
\noindent\textbf{Example.}
Let $q=5$, $(a_1,a_2,a_3)=(1,2,3)$, and take the partitions
\[
    \begin{aligned}
        P_1&=\{0,1\},   & P_2&=\{2,3,4\},\\
        Q_1&=\{0,2\},   & Q_2&=\{1,3,4\}.
    \end{aligned}
\]
All arithmetic is modulo $5$. The difference sets are
$D_1=\{0,1,2,4\}$ and $D_2=\FF_5$. Thus
$|\mathcal C|=4+5+5=14$, giving a $(6,5)$-PA. For example,
$f_{1,2}(x)=x+2$ is covered at position $0$. In the coordinate
order $(0,1,2,3,4,\infty)$, its extension is
\[
    (2,3,4,0,1)\ \longmapsto\ (\infty,3,4,0,1,2).
\]
The affine permutations of slope $3$ are extended simply by
appending $\infty$.

\medskip
\noindent\textbf{Compact representation.}
An affine-based PE array is completely specified by the selected
slopes, the two partitions, and the extension rule. In particular,
the partitions can be represented by label functions
\begin{equation}
    \begin{split}
        \lambda_P(x)&=i \quad\Longleftrightarrow\quad x\in P_i,\\
        \lambda_Q(y)&=i \quad\Longleftrightarrow\quad y\in Q_i,
    \end{split}
    \label{eq:partition-labels}
\end{equation}
for $x,y\in\FF_q$. These functions can be stored as two arrays
of length $q$. An additional array indexed by the nonzero field
elements records the index of each selected slope (and a special
value for unused slopes). The total representation requires
$O(q)$ words, assuming a fixed field enumeration with unit-cost
indexing as in Section~\ref{sec:affine-decoding}. No explicit
list of the difference sets or extended permutations is needed.

For the extension rule, we choose the first position in the
fixed field enumeration satisfying
\begin{equation}
    \lambda_P(x)=i\quad\text{and}\quad\lambda_Q(a_i x+b)=i.
    \label{eq:affine-extension-rule}
\end{equation}
Given an affine parameter pair, one can decide whether it
represents a codeword and, if so, compute its extension by a
single scan of the $q$ original positions, followed by writing
the extended permutation. If the slope is unused, or if the
slope is $a_i$ with $i\leq s$ and there is no eligible position,
the pair is rejected. If the slope is $a_{s+1}$, no position
search is required. Under the unit-cost model, this procedure
requires $O(q)$ time and $O(1)$ auxiliary words besides the
partition representation, input parameters, and output.

Two properties will be especially useful for decoding: every
extended codeword has a unique underlying affine parameter pair,
and it differs from the underlying affine permutation at no more
than one of the original $q$ positions. The additional coordinate
and the location of $\infty$ distinguish the extended word from
its underlying affine permutation. We exploit these properties
in Section~4 to adapt the pair-reconstruction framework developed in
Section~\ref{sec:decoding}.

\section{Decoding Permutation Arrays}
\label{sec:decoding}
\label{sec:affine-decoding}

We first develop a common candidate-generation and filtering procedure
for arrays of length $n$ and minimum Hamming distance at least $n-1$.
It will also be applied to the underlying arrays of PE constructions in
Section~\ref{sec:pe-decoding}. We work in a unit-cost model for array
access and word operations on indices, identifiers, and counters. When
using a finite field, we assume a fixed field representation and
enumeration with unit-cost arithmetic and indexing. A word can store a
field element or an integer of $O(\log n)$ bits.

\subsection{Pair reconstruction and frequent-candidate filtering}
\label{sec:pair-reconstruction}

Let $\mathcal A$ be an $(n,n-1)$-PA, where $n\geq2$. Two distinct
codewords cannot agree at two distinct positions. Thus for a word
$u\in[n]^n$ (not necessarily a permutation), each pair of positions
$x,y$, $x\ne y$, determines at most one candidate in $\mathcal A$
agreeing with $u$ at both positions. We refer to the operation of
finding this candidate, or reporting that none exists, as
\emph{pair reconstruction}. Candidates are represented by identifiers
of constant word size, for example their indices in an explicit array
or their affine parameter pairs.

Partition the positions, in a fixed order, into consecutive triples.
If two positions remain, use them as a block of size two; if one
position remains, merge it with the preceding triple to form a block
of size four. Let $T_1,\ldots,T_h$ be the resulting blocks and let
$H=\sum_{i=1}^h\binom{|T_i|}{2}$. The numbers of blocks and pairs are
\begin{equation}
\begin{array}{c|c|c}
 n\bmod 3 & h & H\\ \hline
 0 & n/3 & n\\
 1 & (n-1)/3 & n+2\\
 2 & (n+1)/3 & n-1
\end{array}
\label{eq:pair-block-counts}
\end{equation}
For each pair of distinct positions in a block, perform pair
reconstruction. Discard unsuccessful queries and process the resulting
sequence $L$ of identifiers, with repetitions retained, as a stream.
Its length $\ell$ is at most $H\leq n+2$.

We apply the frequent-elements algorithm of Misra and Gries
\cite{MisraGries1982} with five counters. Each occupied counter stores
one identifier and a positive count. When a candidate is generated,
increment its count if already stored, or insert it with count one if
there is a free counter. Otherwise, decrement all five counts by one,
delete the identifiers whose counts become zero, and discard the
current candidate. Each decrement step cancels six occurrences of
distinct identifiers, so there are at most $\lfloor\ell/6\rfloor$
such steps. Any identifier occurring more than $\ell/6$ times therefore
survives. The stream need not be stored, and processing it takes
$O(\ell)$ time and $O(1)$ auxiliary words, provided that each
identifier can be compared in constant time.

\begin{lemma}[Candidate filtering]\label{lem:frequent-candidate}
If $u$ agrees with a permutation $\pi\in\mathcal A$ at more than
$n/2$ positions, then the identifier of $\pi$ survives the five-counter
filtering procedure. In particular, all such permutations occur in the
list of at most five surviving candidates. If pair reconstruction
requires $O(T)$ time and $O(1)$ auxiliary words per query, then this
list can be obtained in $O(n(T+1))$ time using $O(1)$ auxiliary words.
\end{lemma}

\begin{proof}
Let $S$ be the set of positions at which $u$ agrees with $\pi$, and put
$s_i=|S\cap T_i|$. Every pair of positions in $S\cap T_i$ generates
$\pi$, since pair reconstruction is unique. Thus its frequency $F$
in $L$ satisfies
\[
    F\geq\sum_{i=1}^h\binom{s_i}{2}
      \geq\sum_{i=1}^h(s_i-1)=|S|-h.
\]
By~\eqref{eq:pair-block-counts},
\[
    h+H/6=\begin{cases}
      n/2,&n\equiv0,1\pmod3,\\
      n/2+1/6,&n\equiv2\pmod3.
    \end{cases}
\]
Since $|S|$ is an integer greater than $n/2$, it is at least
$n/2+1/2$; hence $F>H/6\geq\ell/6$. The identifier of $\pi$ survives
by the Misra--Gries guarantee. There are at most $n+2$ pair queries,
and each takes $O(T)$ time followed by constant-time processing.
All blocks, pairs, and counter updates can be generated on the fly,
which proves the time and space bounds.
\end{proof}

The strict-majority assumption in Lemma~\ref{lem:frequent-candidate}
is weaker than the unique-decoding guarantee for an $(n,n-1)$-PA
when $n$ is odd. The lemma provides a list, rather than assuming
that a strict-majority candidate is unique. This distinction is
important for PE decoding.

\subsection{Decoding arbitrary permutation arrays}
\label{sec:arbitrary-decoding}

\begin{proof}[Proof of Theorem~\ref{thm:arbitrary-decoding}]
Let $\mathcal C=\{\pi_1,\ldots,\pi_K\}$ be an $(n,n-1)$-PA.
For each of the $H$ pairs of positions $x,y$ used in
\eqref{eq:pair-block-counts}, precompute the table
\begin{equation}
    R_{x,y}(a,b)=
    \begin{cases}
      j,&\pi_j(x)=a\text{ and }\pi_j(y)=b,\\
      0,&\text{if no such codeword exists}.
    \end{cases}
    \label{eq:pair-lookup}
\end{equation}
The table is well-defined by the minimum-distance property. Each
pair query requires one lookup, so $T=O(1)$. The tables contain
$O(n)$ arrays of size $n^2$, and the explicit codewords occupy
$O(nK)=O(n^3)$ words by~\eqref{eq:upper}. Initializing the tables
and filling their entries takes $O(n^3+nK)=O(n^3)$ time.

Let $w$ be the received word and suppose that it differs from the
transmitted codeword in at most $t=\lfloor n/2\rfloor-1$ positions.
Then the transmitted permutation agrees with $w$ at more than $n/2$
positions. Lemma~\ref{lem:frequent-candidate}, applied with $u=w$,
finds a list of at most five candidates in $O(n)$ time. Compute
$\hd(w,\pi_j)$ for each surviving identifier $j$ by scanning the
stored permutation. Return the candidate within distance $t$, if
one exists; otherwise report failure. The transmitted codeword is
in the list and is the unique candidate within distance $t$, by
Equation~\eqref{eq:radius}. Testing the candidates and writing the output
require $O(n)$ time. The counters, indices, and distance calculations
require only $O(1)$ auxiliary words. This proves Theorem~\ref{thm:arbitrary-decoding}.
\end{proof}

\subsection{Decoding affine permutation arrays}
\label{sec:affine-candidates}

Every element of $\AGL(1,q)$ is represented by a pair
$(a,b)\in\FF_q^*\times\FF_q$ and is given by $f_{a,b}(x)=ax+b$.
Encoding a pair requires $O(q)$ time if the complete permutation is
to be reported. For distinct field elements $x,y$, the affine map
agreeing with a word $u$ at $x,y$ is determined by
\begin{equation}
    a=\frac{u_y-u_x}{y-x},\qquad b=u_x-ax.
    \label{eq:affine-reconstruction}
\end{equation}
If $a=0$, no affine permutation agrees at both positions and the
query is unsuccessful. Otherwise, $(a,b)$ is the unique candidate.
Thus pair reconstruction takes $O(1)$ field operations without any
lookup tables.

\begin{proof}[Proof of Theorem~\ref{thm:affine-decoding} for $\AGL(1,q)$]
Let $w$ be within distance $t=\lfloor q/2\rfloor-1$ of the transmitted
affine permutation. It agrees with this permutation at more than $q/2$
positions. Use Lemma~\ref{lem:frequent-candidate} with
$\mathcal A=\AGL(1,q)$ and $u=w$, reconstructing candidates by
\eqref{eq:affine-reconstruction}. For each of the at most five
surviving pairs, scan $w$ to evaluate
\[
    D(a,b)=|\{x\in\FF_q:w_x\ne ax+b\}|.
\]
Return the pair satisfying $D(a,b)\leq t$ (or output its permutation).
Such a pair exists and is unique since $2t<q-1$. If no pair satisfies
the test, report failure. Candidate generation, filtering, checking,
and explicit output together take $O(q)$ time and use $O(1)$ auxiliary
words. The affine code itself requires only the specification of the
field and the parameter range, and no decoding tables. This proves
the affine-group case of Theorem~\ref{thm:affine-decoding}.
\end{proof}

\section{Decoding Permutation Arrays Obtained by Partition and Extension}
\label{sec:pe-decoding}

Let $\Pi=(\mathcal M,\mathcal P,\mathcal Q)$ be a distance-$n$
partition system on $[n]$ with $s+1$ blocks. Write
$\mathcal A=\bigcup_{i=1}^{s+1}M_i$ and
$\mathcal C=\operatorname{ext}(\Pi)$. By Definition~\ref{def:partition-system}
and Theorem~\ref{thm:pe}, $\mathcal A$ is an $(n,n-1)$-PA and
$\mathcal C$ is an $(n+1,n)$-PA. The guaranteed decoding radius of
$\mathcal C$ is
\begin{equation}
    t=\left\lfloor\frac{n-1}{2}\right\rfloor.
    \label{eq:pe-radius}
\end{equation}
The received word $w$ belongs to $X^{n+1}$, where
$X=[n]\cup\{\infty\}$, and may contain repeated symbols.

\subsection{Projection onto the original alphabet}
\label{sec:pe-projection}

A codeword of $\mathcal C$ is the extension of an underlying
permutation $\pi\in\mathcal A$, either at some position $k\in[n]$ or
by appending $\infty$. Deleting the last coordinate of a received word
may introduce an extra disagreement with $\pi$ at the extension
position. Instead, define the projected word $u\in[n]^n$ by
\begin{equation}
    u_x=\begin{cases}
       w_x,& w_x\in[n],\\
       w_\infty,& w_x=\infty,\ w_\infty\in[n],\\
       0,& w_x=w_\infty=\infty.
    \end{cases}
    \label{eq:pe-projection}
\end{equation}
Any fixed original symbol can replace $0$ in the last case.
Each requested entry of $u$ can be computed in constant time
from $w$, without storing the projected word explicitly.

\begin{lemma}\label{lem:pe-projection}
Let $\pi\in S_n$, let $c=\operatorname{ext}_k(\pi)$ for $k\in X$,
and let $w\in X^{n+1}$. If $u$ is given by~\eqref{eq:pe-projection},
then
\begin{equation}
    \hd(u,\pi)\leq\hd(w,c).
    \label{eq:pe-projection-bound}
\end{equation}
\end{lemma}

\begin{proof}
If $k=\infty$, then $c_x=\pi(x)$ for every original position $x$.
Whenever $w_x=c_x$, we have $u_x=w_x=\pi(x)$. Thus every disagreement
between $u$ and $\pi$ corresponds to a disagreement between $w$ and
$c$ at an original position.

If $k\in[n]$, the same argument applies at all $x\ne k$. Moreover,
if $w_k=c_k=\infty$ and $w_\infty=c_\infty=\pi(k)$, then
$u_k=\pi(k)$ by~\eqref{eq:pe-projection}. Consequently,
\[
    \mathbf{1}_{\{u_k\ne\pi(k)\}}
    \leq \mathbf{1}_{\{w_k\ne c_k\}}+
         \mathbf{1}_{\{w_\infty\ne c_\infty\}}.
\]
Summing these inequalities proves~\eqref{eq:pe-projection-bound}.
\end{proof}

For example, for $c=(\infty,3,4,0,1,2)$ in the $(6,5)$-PA of
Section~\ref{sec:affine-pe}, the received word
$w=(\infty,\infty,4,0,1,2)$ is projected to $u=(2,2,4,0,1)$.
This word differs from the underlying permutation $(2,3,4,0,1)$ at
only one position, despite the repeated occurrences of $\infty$ in $w$.

If $\hd(w,c)\leq t$ for the transmitted codeword $c$ with underlying
permutation $\pi$, Lemma~\ref{lem:pe-projection} gives at least
\begin{equation}
    n-t=\left\lfloor\frac n2\right\rfloor+1
    \label{eq:pe-good-positions}
\end{equation}
agreement positions between $u$ and $\pi$. We can therefore apply
Lemma~\ref{lem:frequent-candidate} to $\mathcal A$ and the projected
word. In particular, when $n$ is odd, $t$ is larger by one than the
unique-decoding radius guaranteed for the underlying $(n,n-1)$-PA.
We do not attempt to uniquely decode $u$; the final distance test
must be applied to the extended codewords and the original word $w$.

\subsection{Decoding general PE arrays}
\label{sec:general-pe-decoding}

Since the internal distance of each block $M_i$ is $n$, a single
coordinate value determines at most one permutation within that block.
For each $i$, store the permutations of $M_i$ and precompute the
single-position lookup table
\begin{equation}
    R_i(x,a)=\begin{cases}
       j,&\pi_{i,j}(x)=a,\\
       0,&\text{if no such permutation belongs to }M_i,
    \end{cases}
    \label{eq:single-lookup}
\end{equation}
where $\pi_{i,j}$ denotes the $j$th permutation in $M_i$. Since
$|M_i|\leq n$, the permutations and table together require $O(n^2)$
words per block. The complete representation, including the partition
labels as in~\eqref{eq:partition-labels}, has size $O((s+1)n^2)$.
The tables can be constructed in the same asymptotic time.

To reconstruct a candidate for a pair of positions $x,y$ from $u$,
scan the $s+1$ blocks. In block $i$, find the candidate index
$R_i(x,u_x)$ and, if nonzero, check whether its value at $y$ is $u_y$.
At most one permutation in the entire underlying array satisfies
both conditions. This gives $O(s+1)$-time pair reconstruction,
with constant auxiliary space.

For any underlying candidate, determine its block $i$. For $i\leq s$,
scan for the first eligible extension position $k\in P_i$ with
$\pi(k)\in Q_i$, rejecting the candidate if none exists. If $i=s+1$,
set $k=\infty$. For a nonrejected candidate, evaluate the Hamming
distance between its extension and $w$ directly from~\eqref{eq:extension},
without storing an intermediate permutation. This validation takes
$O(n)$ time and $O(1)$ auxiliary words using the stored block and
partition representation.

\begin{proof}[Proof of Theorem~\ref{thm:general-pe-decoding}]
Generate candidates from the projected word~\eqref{eq:pe-projection},
using the pair reconstruction just described and the five-counter
procedure of Lemma~\ref{lem:frequent-candidate}. By~\eqref{eq:pe-good-positions},
the transmitted underlying permutation survives. Test each surviving
candidate for membership in $\mathcal C$ and for distance at most
$t$ from $w$ after extension. The prescribed extension rule reconstructs
the transmitted codeword exactly, so it passes the test. It is unique
because $2t<n\leq\hd(\mathcal C)$.

By Lemma~\ref{lem:frequent-candidate}, candidate generation and
filtering take $O((s+1)n)$ time; validation and output take $O(n)$
time since there are at most five candidates. Projection, lookup,
filtering, and validation use only $O(1)$ auxiliary words. The total
stored representation occupies $O((s+1)n^2)$ words, proving Theorem~\ref{thm:general-pe-decoding}.
\end{proof}

Alternatively, one can process each block separately using only
single-position queries~\eqref{eq:single-lookup}. The transmitted
underlying permutation occurs in more than half of the queries
within its block, so one Misra--Gries counter (majority vote) suffices
in each block. Testing the resulting candidate after extension gives
the same time and space bounds. This alternative does not require
that the blocks be cosets of groups.

\subsection{Decoding affine-based PE arrays}
\label{sec:pe-linear}

For affine-based PE with $n=q$, we use the compact representation of
Section~\ref{sec:affine-pe}, and interpret the projection in
Lemma~\ref{lem:pe-projection} over $\FF_q$ using a fixed enumeration.
The affine formula~\eqref{eq:affine-reconstruction} replaces the
single-position tables and the block scan: a pair of positions
immediately determines an affine parameter pair (or no candidate).
We may generate candidates from all of $\AGL(1,q)$, not only its
selected blocks, since unused slopes are rejected during validation.

\begin{proof}[Proof of Theorem~\ref{thm:affine-decoding} for PE]
Apply Lemma~\ref{lem:frequent-candidate} with
$\mathcal A=\AGL(1,q)$ to the projected word $u$ and use
\eqref{eq:affine-reconstruction} for pair reconstruction.
By~\eqref{eq:pe-good-positions}, the correct affine pair survives.
For each surviving pair $(a,b)$, use the slope-index array and the
partition labels to reconstruct its codeword by the fixed rule
\eqref{eq:affine-extension-rule}. Reject unused slopes or uncovered
permutations. For a valid candidate, evaluate the distance of the
extended codeword from $w$ and return it if the distance is at most
$t=\lfloor(q-1)/2\rfloor$. As in the general PE case, the transmitted
codeword is reconstructed and is the only one satisfying the distance
test. Report failure if no candidate passes.

Pair reconstruction now takes constant time, so the entire stream is
processed in $O(q)$ time. Membership testing, extension, distance
calculation, and explicit output take $O(q)$ time for the constant-size
candidate list. These operations require only the $O(q)$-word
partition representation and $O(1)$ additional words. Neither the
projected word nor the full underlying or extended array is stored.
This completes the proof of Theorem~\ref{thm:affine-decoding}.
\end{proof}

\section{Algorithms for Computing Improved Partitions}
\label{sec:partition-algorithms}

Several approaches to computing partition systems for PE have been
investigated. In particular, Bereg \etal~\cite[Section~6]{BeregEtAl2020PE}
proposed greedy and integer linear programming (ILP) algorithms for
optimizing one partition while keeping the other partition and the
permutation blocks fixed, as well as methods for selecting the blocks.
Other natural approaches include alternating optimization of the two
partitions, local search, and randomized restarts. Here we describe an
incremental evaluation scheme for local search specialized to affine-based
PE arrays.

\medskip
\noindent\textbf{Incremental local search.}
Fix $s$ and distinct slopes $a_1,\ldots,a_{s+1}$ as in
Section~\ref{sec:affine-pe}. By~\eqref{eq:affine-pe-cardinality}, the
objective is to maximize
\begin{equation}
    F(\mathcal P,\mathcal Q)=q+\sum_{i=1}^s |Q_i-a_iP_i|.
    \label{eq:partition-objective}
\end{equation}
For $1\leq i\leq s$ and $b\in\FF_q$, define the coverage counter
\[
    c_i(b)=|\{(x,y)\in P_i\times Q_i:y-a_ix=b\}|.
\]
Thus $c_i(b)$ is the number of eligible extension positions for
$f_{a_i,b}$, and
\[
    F(\mathcal P,\mathcal Q)
      =q+\sum_{i=1}^s\sum_{b\in\FF_q}\mathbf{1}_{\{c_i(b)>0\}}.
\]
Consider moving an element $x$ from $P_i$ to $P_j$, where $i\ne j$.
Only the counters in blocks $i$ and $j$ are affected. The change in
$F$, evaluated using the counters before the move, is
\begin{equation}
    \Delta_P(x;i,j)=
    \sum_{y\in Q_j}\mathbf{1}_{\{c_j(y-a_jx)=0\}}
    -\sum_{y\in Q_i}\mathbf{1}_{\{c_i(y-a_ix)=1\}}.
    \label{eq:delta-p}
\end{equation}
If the move is accepted, decrement $c_i(y-a_ix)$ for every $y\in Q_i$
and increment $c_j(y-a_jx)$ for every $y\in Q_j$. Since distinct
symbols give distinct intercepts for fixed $x$, each affected counter
changes by exactly one. Similarly, the change in $F$ when moving a
symbol $y$ from $Q_i$ to $Q_j$ is
\begin{equation}
    \Delta_Q(y;i,j)=
    \sum_{x\in P_j}\mathbf{1}_{\{c_j(y-a_jx)=0\}}
    -\sum_{x\in P_i}\mathbf{1}_{\{c_i(y-a_ix)=1\}}.
    \label{eq:delta-q}
\end{equation}
The corresponding counters are updated analogously. Here the nonzero
slopes ensure that distinct positions give distinct intercepts for
fixed $y$.

Under the unit-cost model, with class lists supporting constant-time
insertion and deletion and counters indexed by field elements,
evaluating or performing a move in
$\mathcal P$ takes $O(|Q_i|+|Q_j|)$ time, and a move in $\mathcal Q$
takes $O(|P_i|+|P_j|)$ time. The counters can be initialized in
$O(sq+\sum_{i=1}^s|P_i||Q_i|)$ time and require $O(sq)$ words of
storage. For approximately balanced classes with $s=\Theta(\sqrt q)$,
a move takes $O(\sqrt q)$ time.

Starting from an initial partition system, one may examine moves in
both partitions, accepting moves that increase $F$ and preserve
nonempty classes, until a local optimum is reached. Randomized
restarts and different choices of slopes and $s$ can be used to explore
other solutions. This approach operates entirely on partition classes
and affine parameters; it does not require storing the permutations of
$\AGL(1,q)$ or the extended array. A resulting partition system gives a
certificate of its lower bound through~\eqref{eq:partition-objective}
and Theorem~\ref{thm:pe}.

\section{New Lower Bounds for \texorpdfstring{$M(n,n-1)$}{M(n,n-1)}}
\label{sec:lower-bounds}

Table~\ref{tab:mn-nminusone} presents an updated compilation of lower
bounds for $M(n,n-1)$ for $3\leq n\leq600$. It combines the known
bounds from the PE literature~\cite{BeregMoralesSudborough2017,BeregEtAl2020PE},
other previously published constructions, bounds derived from MOLS
(including the compilations and recent improvements in
\cite{MillerEtAl2024MOLS,Rosin2026MOLS}), and the improved partition systems considered in this paper.
The entry in row $10r$ and column $j$ is a lower bound for
$M(10r+j,10r+j-1)$.

In the prime-field case, we also use partitions into arithmetic
progressions and assign distinct slopes to the parts by maximum-weight
bipartite matching, with weight $|Q_i-aP_i|$ for the assignment of
slope $a$ to part $i$. In this way, improved partitions were obtained
for 90 lengths $n=p+1$, where $p$ is prime. For example, the bounds
for $n=294$, $558$, and $600$ improve from $5088$, $13329$, and
$14828$ in~\cite{BeregEtAl2020PE} to $5238$, $13525$, and $15096$,
respectively. PE applied to arrays from MOLS also yields improved
bounds, including $M(46,45)\geq315$ and $M(55,54)\geq432$ using the MOLS of orders $45$ and $54$, respectively,
from~\cite{Rosin2026MOLS}. For $n=46$ and $51$, all seven blocks of the respective base arrays
are extended, retaining $315$ and $350$ permutations, respectively.
For $n=55$, eight of the nine blocks from the MOLS of order $54$
are extended in full, yielding $432$ permutations. Five further improvements are obtained
from affine groups over nonprime fields: at lengths $33$, $126$, $129$,
$244$, and $344$, the respective bounds are $194$, $1375$, $1473$,
$3555$, and $6090$.

The bound $M(274,273)\geq4095$ is obtained by extending all
15 blocks of an array derived from 15 MOLS of order $273=16\cdot17+1$,
constructed using Wilson's method~\cite{Wilson1974MOLS}. We also
independently reconstructed the remaining 70 previously recorded
MOLS-based PE certificates using Wilson-type constructions,
a difference matrix of order 75~\cite{AbelColbournWojtas2004}, and a
pairwise balanced design of order 254~\cite{Greig1999PBD}.
For each of these 71 certificates, every permutation of the selected
base blocks is retained by PE. The certificates record the base
permutation blocks and partition classes, from which the extended
arrays can be reconstructed. All 235 available PE certificates have
been checked; 225 attain the corresponding bound in Table~\ref{tab:mn-nminusone}.

\begingroup
\small
\setlength{\tabcolsep}{4pt}
\setlength{\LTcapwidth}{\linewidth}
\renewcommand{\arraystretch}{1.02}
\begin{longtable}{r|rrrrrrrrrr}
\caption{Lower bounds for $M(n,n-1)$ for $3\leq n\leq600$.
The entry in row $10r$ and column $j$ corresponds to $n=10r+j$.
Bold entries indicate improved lower bounds obtained in this work.}
\label{tab:mn-nminusone}\\
\toprule
$n$ & 0 & 1 & 2 & 3 & 4 & 5 & 6 & 7 & 8 & 9 \\
\midrule
\endfirsthead
\multicolumn{11}{c}{\tablename\ \thetable\ (continued)}\\
\toprule
$n$ & 0 & 1 & 2 & 3 & 4 & 5 & 6 & 7 & 8 & 9 \\
\midrule
\endhead
\midrule
\multicolumn{11}{r}{\footnotesize Continued on the next page}\\
\endfoot
\bottomrule
\endlastfoot
0 & -- & -- & -- & 6 & 12 & 20 & 18 & 42 & 56 & 72 \\
10 & 49 & 110 & 112 & 156 & 59 & 90 & 240 & 272 & 90 & 342 \\
20 & 120 & 147 & 121 & 506 & 168 & 600 & 150 & 702 & \textbf{149} & 812 \\
30 & \textbf{176} & 930 & 992 & \textbf{194} & 165 & 210 & 288 & 1332 & 255 & 195 \\
40 & 280 & 1640 & \textbf{291} & 1806 & \textbf{311} & 315 & \textbf{315} & 2162 & 480 & 2352 \\
50 & 392 & \textbf{350} & 260 & 2756 & 486 & \textbf{432} & 392 & 399 & 399 & 3422 \\
60 & 493 & 3660 & 519 & 504 & 4032 & 576 & 455 & 4422 & \textbf{597} & 414 \\
70 & 420 & 4970 & \textbf{648} & 5256 & \textbf{674} & 525 & 525 & 462 & 546 & 6162 \\
80 & 800 & 6480 & 810 & 6806 & \textbf{820} & 595 & \textbf{595} & 522 & 616 & 7832 \\
90 & 902 & \textbf{720} & 644 & \textbf{644} & 564 & 570 & 1056 & 9312 & \textbf{1025} & 792 \\
100 & 800 & 10100 & \textbf{1103} & 10506 & \textbf{1121} & 735 & 735 & 11342 & \textbf{1181} & 11772 \\
110 & \textbf{1215} & 666 & 1456 & 12656 & 1277 & 805 & 805 & 936 & 936 & 714 \\
120 & 840 & 14520 & 1452 & 738 & 744 & 15500 & \textbf{1375} & 16002 & 16256 & \textbf{1473} \\
130 & 903 & 17030 & \textbf{1592} & 931 & 931 & 945 & 952 & 18632 & \textbf{1699} & 19182 \\
140 & \textbf{1737} & 987 & 987 & 1430 & 2016 & \textbf{1872} & 1015 & 1029 & 1029 & 22052 \\
150 & \textbf{1927} & 22650 & \textbf{1964} & 1224 & 1232 & 1232 & 1085 & 24492 & \textbf{2078} & 1106 \\
160 & 1440 & 1440 & 1458 & 26406 & \textbf{2198} & 1155 & 1155 & 27722 & \textbf{2294} & 28392 \\
170 & 2366 & 1368 & 1368 & 29756 & \textbf{2402} & 1225 & 2464 & 2214 & 1593 & 31862 \\
180 & \textbf{2518} & 32580 & \textbf{2564} & 1281 & 1288 & 1665 & 1665 & 1870 & 1870 & 1512 \\
190 & 1512 & 36290 & \textbf{2775} & 37056 & \textbf{2829} & 1365 & 1365 & 38612 & \textbf{2943} & 39402 \\
200 & \textbf{2961} & 1608 & 1407 & 1421 & 1421 & 1640 & 1640 & 1863 & 2912 & 2912 \\
210 & 2299 & 44310 & \textbf{3215} & 1491 & 1491 & 1505 & 1512 & 1736 & 1736 & 2190 \\
220 & 2190 & 2652 & 2652 & 49506 & \textbf{3516} & 2902 & \textbf{2025} & 51302 & \textbf{3610} & 52212 \\
230 & \textbf{3636} & 1617 & 1624 & 54056 & \textbf{3728} & 1645 & 1645 & 1659 & 1659 & 56882 \\
240 & \textbf{3866} & 57840 & \textbf{3913} & 58806 & \textbf{3555} & 1715 & 1715 & 2964 & 2964 & 1743 \\
250 & 1743 & 62750 & \textbf{4157} & 3036 & 3027 & 2286 & 65280 & 65792 & \textbf{4355} & 3108 \\
260 & 3108 & 2088 & 2096 & 68906 & \textbf{4457} & 2120 & 2120 & 2670 & 2670 & 72092 \\
270 & \textbf{4598} & 73170 & \textbf{4656} & 4368 & \textbf{4095} & 3575 & 3575 & 76452 & \textbf{4798} & 2511 \\
280 & 2511 & 78680 & \textbf{4914} & 79806 & \textbf{4962} & 3420 & 3420 & 2009 & 4896 & 83232 \\
290 & 5202 & 1746 & 1752 & 85556 & \textbf{5238} & 1770 & 2072 & 2970 & 2980 & 3588 \\
300 & 3588 & 2107 & 2114 & 2121 & 4560 & 4575 & 4575 & 93942 & \textbf{5599} & 2163 \\
310 & 2170 & 96410 & \textbf{5695} & 97656 & \textbf{5755} & 3150 & 3150 & 100172 & \textbf{5869} & 3190 \\
320 & 4800 & 4815 & 4815 & 5168 & 5168 & 3900 & 3900 & 2289 & 2952 & 2961 \\
330 & 2961 & 109230 & \textbf{6261} & 2664 & 2664 & 3015 & \textbf{3015} & 113232 & \textbf{6419} & 2373 \\
340 & 2373 & 3410 & 3420 & 117306 & \textbf{6090} & 2415 & 2415 & 120062 & \textbf{6699} & 121452 \\
350 & \textbf{6761} & 4212 & 6336 & 124256 & \textbf{6884} & 3195 & 3195 & 3213 & 3213 & 128522 \\
360 & \textbf{7112} & 129960 & 7220 & 2541 & 2548 & 3650 & 2555 & 134322 & \textbf{7298} & 5535 \\
370 & 5535 & 5565 & 5565 & 138756 & \textbf{7466} & 5625 & 5625 & 4901 & 4901 & 143262 \\
380 & \textbf{7652} & 4572 & 4572 & 146306 & \textbf{7759} & 5775 & 5775 & 5805 & 5805 & 150932 \\
390 & \textbf{7951} & 6256 & 6256 & 3144 & 2758 & 2765 & 3168 & 157212 & \textbf{8235} & 2793 \\
400 & 6000 & 160400 & \textbf{8403} & 6045 & 6045 & 4444 & 3240 & 6105 & 6105 & 166872 \\
410 & \textbf{8571} & 5343 & 5343 & 4956 & 4956 & 4140 & 7488 & 7481 & 6255 & 175142 \\
420 & \textbf{8880} & 176820 & \textbf{8942} & 6345 & 6345 & 6800 & 6800 & 5124 & \textbf{5124} & 4290 \\
430 & 4730 & 185330 & \textbf{9262} & 187056 & \textbf{9318} & 6525 & 6525 & 7866 & 7866 & 192282 \\
440 & \textbf{9582} & 6615 & 6615 & 195806 & \textbf{9712} & 5785 & 5785 & 4917 & 6720 & 201152 \\
450 & \textbf{9838} & 6765 & 6765 & 3171 & 3178 & 6825 & 6825 & 208392 & \textbf{10084} & 7344 \\
460 & 7344 & 212060 & \textbf{10232} & 213906 & \textbf{10297} & 6975 & 6975 & 217622 & \textbf{10409} & 5159 \\
470 & \textbf{5159} & 7065 & 7065 & 7095 & 7095 & 8550 & 8550 & 7155 & 7155 & 228962 \\
480 & \textbf{10847} & 7215 & 7215 & 7245 & 7245 & 3872 & 4374 & 236682 & \textbf{11153} & 7335 \\
490 & 7335 & 240590 & \textbf{11237} & 7888 & 7888 & \textbf{5434} & 7440 & 7455 & 7455 & 248502 \\
500 & \textbf{11493} & 4008 & 4518 & 252506 & \textbf{11633} & 7575 & 7575 & 7605 & 7605 & 258572 \\
510 & \textbf{11837} & 7665 & 261632 & 11264 & 9234 & 7725 & 7725 & 6204 & 6204 & 7785 \\
520 & 7785 & 270920 & \textbf{12264} & 273006 & \textbf{12348} & 7875 & 7875 & 8432 & 8432 & 279312 \\
530 & 12696 & 7965 & 7965 & 6396 & 6396 & 8025 & 8025 & 8055 & 8055 & 8085 \\
540 & 8085 & 292140 & \textbf{12984} & 8145 & 9792 & 9792 & 3822 & 298662 & \textbf{13170} & 4392 \\
550 & 4392 & 9918 & 9918 & 3871 & 3878 & 3885 & 3892 & 309692 & \textbf{13525} & 6708 \\
560 & 8400 & 8400 & 3934 & 316406 & \textbf{13765} & 3955 & 3955 & 4536 & 3976 & 323192 \\
570 & \textbf{13987} & 325470 & \textbf{14085} & 4011 & 8610 & 12650 & 12650 & 332352 & \textbf{14403} & 4053 \\
580 & 4060 & 4648 & 4648 & 5830 & 5830 & 4680 & 4680 & 343982 & \textbf{14653} & 10602 \\
590 & 10602 & 10030 & 8880 & 351056 & \textbf{14850} & 8925 & 8925 & 4179 & 4784 & 358202 \\
600 & \textbf{15096} & -- & -- & -- & -- & -- & -- & -- & -- & -- \\
\end{longtable}
\endgroup


\end{document}